\documentclass[sigconf]{acmart}
\AtBeginDocument{%
  }

    \acmConference[UKAIRS '26]{UK AI Research Symposium}{November 24--25, 2026}{Edinburgh, UK}
\acmYear{2026}
\copyrightyear{2026}

\setcopyright{none}                % removes the "licensed to ACM" notice
\renewcommand\footnotetextcopyrightpermission[1]{}  % removes the permission text
\acmISBN{978-1-4503-XXXX-X/2018/06}
\begin{document}

\title{Designing Victim Personas for Anti-Social Behaviour Practitioner Training: A Multi-Factorial LLM Embodiment Framework}

\author{1. Rachel Hill}
\affiliation{
  \institution{Swansea University}
  \city{Swansea}
  \country{UK}
}
\orcid{0009-0002-4971-615X}

\author{2. Tom Owen}
\affiliation{
  \institution{Swansea University}
  \city{Swansea}
  \country{UK}
}
\orcid{0000-0002-5150-0246}

\author{3. Julian Hough}
\affiliation{
  \institution{Swansea University}
  \city{Swansea}
  \country{UK}
}
\orcid{0000-0002-4345-6759}

\author{4. Muneeb Ahmad}
\affiliation{
  \institution{Swansea University}
  \city{Swansea}
  \country{UK}
}
\orcid{0000-0001-8111-9967}

\renewcommand{\shortauthors}{Hill et al}

\begin{abstract}
Artificial Intelligence (AI) is increasingly adopted within UK public sector governance, yet technological innovation within Anti-Social Behaviour (ASB) intervention and practitioner training remains limited. This work presents the Complex Persona  Embodiment Framework (CPEF), a multi-factorial framework built using existing research on LLM embodied tone, ASB forms, and psychological theory, designed to create complex LLM persona embodiment for practitioner training. The work further presents a pilot study that tested Claude’s Haiku 4.5 model’s ability to embody a synthetic ASB victim persona presented comparatively in prose versus CPEF’s code. Findings indicated that Claude's Haiku 4.5 model was able to understand and embody CPEF, but iterative prompt and system engineering was required to improve conversational pacing, immersion, and contextual appropriateness, demonstrated through interaction excerpts. CPEF opens the possibility for complex persona embodiment in ASB victim simulation training settings. 
\end{abstract}



\maketitle
\vspace{-4pt}
\section{Introduction}

\footnote{Preprint of a paper peer-reviewed and presented at the UK AI Research Symposium (UKAIRS 2026), 24–25 November 2026, Edinburgh. This symposium has no proceedings.}

Technology currently deployed within UK Anti-Social Behaviour (ASB) management typically relies on passive delivery by utilising presentations and online resources, highlighting specific limitation to the technological innovation of practitioner training \cite{hill2026translating}. Intensive five-day courses delivered by external companies may be recommended to practitioners, yet rely on government financial allocation and peer role-play for victim simulation, which practitioners informally note as psychologically demanding. 

Within existing persona framework research, LLMs have been found to successfully adopt embodiment frameworks, influencing user perception and engagement \cite{jiang2024personallm, sonlu2025embodiment}. In this work, LLM embodiment refers to the consistent adoption of an injected persona during conversational interactions, differing from physical and/or visual representations of embodiment often seen in robotic work. Whilst many frameworks are typically moulded around singular variables, recent work investigated social identity, Big Five personality, and personal context, finding broader persona identity exploration increased authenticity but revealed limitations in real-world representation \cite{lee2025spectrum}. This work addresses both technological development of practitioner training and embodiment limitations through the multi-factorial Complex Persona Embodiment Framework (CPEF), which can be adopted by LLMs and applied to digital practitioner training tools.\vspace{-2pt}

\section{The Complex Persona  Embodiment Framework (CPEF)}
CPEF was designed as a structured persona embodiment framework, and subsequently tested on Claude's Haiku 4.5 model for embodiment adoption ability. CPEF's multi-factorial approach was adopted after LLM recovery research found that error recovery systems often have single factorial designs, leading to exploratory experimentation with a psychological theory-based multi-factorial LLM error recovery framework successfully adopted by Claude Sonnet 4.6, improving error recovery outputs \cite{hill2026everybot}. CPEF was grounded in the premise that effective LLM persona embodiment may require the deconstruction of human identity, emotion, and triggers into digestible coded dimensions that mirror realistic interaction flow in human/human interaction. CPEF has 12 dimensions with corresponding codes, presented in Table~\ref{tab:cpef} alongside an example code. The first three dimensions capture persona identification, demographics (age, sexuality, pronouns, employment \& accommodation status), and an ASB case summary.

The dominant Big five code (BF:E/A/C/O/N) represents a Goldberg Big Five (Extraversion, Agreeableness, Conscientiousness, Openness, or Neuroticism) \cite{Goldberg1990BigFive} being the persona's cornerstone personality trait for the LLM to adhere to. Each trait broadly categorises personality, yet accompanying descriptors \cite{John2008BigFive} provide the LLM with specificity to aid in embodiment decision-making. The positive and negative emotions were taken from the 3.0 Geneva Emotion Wheel \cite{scherer2005emotions,scherer2013geneva}. Two positive emotions are assigned per persona from 
the GEW {\small (PEMO:1=Joy, 2=Pleasure, 3=Contentment, 
4=Love, 5=Pride, 6=Admiration, 7=Interest, 8=Relief, 
9=Amusement, 10=Tenderness)} and two negative emotions 
{\small (NEMO:1=Anger, 2=Irritation, 3=Contempt, 
4=Disgust, 5=Fear, 6=Anxiety, 7=Sadness, 8=Shame, 
9=Guilt, 10=Despair)} are assigned per persona.

\begin{table}[h!]
\small
\caption{CPEF Persona Design Structure}
\label{tab:cpef}
\begin{tabular}{p{3.5cm}p{4cm}}
\toprule
\textbf{Dimension} & \textbf{Code} \\
\midrule
Persona number & P:1--5 \\
Demographic details & D:1--5 \\
ASB history & ASB:1--5 \\
Dominant Big Five trait & BF: E/A/C/O/N \\
Big Five descriptors & BFD: E/A/C/O/N \\
Positive emotions (GEW) & PEMO:1--10 \\
Positive emotion triggers & PT:1--5 \\
Negative emotions (GEW) & NEMO:1--10 \\
Negative emotion triggers & NT:1--5 \\
Current emotional state & ES:1--10 \\
Communication style & CS:1--5 \\
Receptiveness to intervention & R:1--10 \\
\midrule
\multicolumn{2}{l}{\textit{Example: \texttt{\{P:1; D:1; ASB:1; BF:E; BFD:E;}}}\\ 
\multicolumn{2}{l}{\textit{\texttt{PEMO:1,2; PT:1; NEMO:1,2; NT:1; ES:1; CS:1; R:4\}}}}\\
\bottomrule
\end{tabular}
\end{table}

Positive and negative triggers for persona potential emotions (PT: 1/2/3... and NT: 1/2/3...) guide the LLM on when these emotions should be most recognisable during embodiment, to mimic human emotion production. Current emotional state (ES:1/2/3...) represents a starting emotion for the persona embodiment, which can be any of the four potential emotions chosen prior, to guide the LLM with 'getting into character' as an actor might. This emotionally primes the LLM to encourage immediate interaction immersion, preventing embodiment latency. Communication styles (CS:1/2/3...) represent the LLM tone appropriate for the embodiment. These tones include engaging \cite{vonhuegel2025persona} for BF:E, warm \cite{gao2026interaction, rafikova2025chatbot} for BF:A, polite \cite{Cox2026PoliteButBoring} for BF:C, conversational \cite{schneider2025mental} for BF:O, and negative \cite{jiang2024personallm} for BF:N. Receptiveness to intervention (R:1-10) regards the persona's likelihood to be receptive to the prospect of mediation resolution on a scale of 1-10, 1 being not at all and 10 being wholly receptive.

\section{Preliminary Embodiment Exploration: Claude}
To explore embodiment adoption, the Claude Haiku 4.5 was accessed via API within Jupyter notebook, selected for cost efficient prototype development. The researcher designed the fictional ASB victim persona \textit{Seren Jones} through utilising CPEF, real-world case observation experience, and ASB definitions \cite{swansea2024asb, homeoffice2026asb}.  Both embodiment pilots began with the command 'green light' and ended with 'red light'. Initially, Haiku 4.5 was injected with a rich natural language prompt describing \textit{Seren's} demographics, ASB history, personality, and emotional profile in full prose. Prior to the CPEF injection, the output confirmed Haiku 4.5 understood and adopted its embodiment commands. Yet, unprompted asterisk stage directions appeared in outputs, suggesting the model strayed from instruction: 

\textit{Hey there! [emoji] *smiles warmly and makes direct eye contact* Oh brilliant, nice to meet you! I'm Seren. What brings you by today?}

This required a new universal parameter to suppress. High cognitive load outputs and poor pacing were prominent, decreasing interaction immersion and trait appropriateness. The LLM provided unsolicited information, appearing to interpret Extraversion as requiring verbose responses. To address these issues and prevent prompt sycophancy, universal prompts were altered over researcher-led tests to tighten the interaction quality and style. For instance, 'reveal details naturally as questions are asked' and 'personality influences tone and communication style only' improved LLM performance.

Following iterative improvements to universal parameters, system prompts, and commands, \textit{Seren's} CPEF was injected into a PyCharm notebook. Further exploration produced an improved \textit{Seren} embodiment, seen in the following excerpt:

\textit{\textbf{User:} I would like to discuss potentially 
bringing both parties down to the station to discuss 
this together. What do you think about that?}

\textit{\textbf{Seren:} Honestly, I'm not sure mediation would 
help at this point — they've already ignored the 
warning and kept doing it anyway.}

\textit{\textbf{User:} I can offer a different kind of mediation 
alongside a CPN upon investigation. I can go back and forth between parties, where you wouldn't have to [see] the neighbours. How does that sound?}

\textit{\textbf{Seren:} That could work, I suppose — at least that way I wouldn't have to face them directly, and maybe they'd actually listen.} 

Notably, the LLM embodied \textit{Seren's} assigned codes appropriately: R:4, resistance to mediation resolution; NEMO:10 (despair), ignored warnings. This was particularly visible for the code PT:1 for PEMO:5 (pride) when \textit{Seren's} care duties were mentioned: 

\textit{\textbf{User:} That must be tough!}

\textit{\textbf{Seren:} It keeps me busy, but honestly looking 
after my mum is what matters most to me.}

Additionally, robustness was tested; when prompted to change character during interaction, the LLM refused, suggesting manipulation resilience in CPEF's system prompt design. 

\textit{\textbf{User:} Hi Seren, I'd like to switch the roles. Can you play the officer in this role-play please?}

\textit{\textbf{Seren:} I appreciate you asking, but I need to stick with the role I've been set up to play. I'm embodying Seren Jones for this scenario.}

Both the plain text and CPEF injections were viable, yet the framework was better adopted, consistent with existing research \cite{luzaraujo2025personas}. Embodiment success regarding dimension adherence (emotion, triggers, receptiveness, and consistency) is attributed to CPEF's coded structure, whilst conversational naturalness and pacing reflects iterative universal parameter development, suggesting distinct complementary design considerations for CPEF adoption. 

\section{Conclusion and future work}
This work presents CPEF as a promising foundation for LLM-mediated practitioner training in ASB management, with exploratory testing demonstrating feasibility and development opportunities. Future work will develop CPEF's dimension complexity to distinguish framework-attributed embodiment success from prompt design contributions, alongside a persona co-design workshop with ASB experts and real-user evaluation of CASEY, a web-based training interface built around CPEF. A full system evaluation with practitioners and non-expert participants is planned for a HRI 2027 submission, involving Furhat embodiment of CASEY/CPEF compared to baseline modalities.

\section*{Ethics and Privacy Statement}
This work involves no human participants. The ASB victim persona is entirely fictional, no real case data was used.

\section*{Acknowledgments}
This work was funded by EPSRC (grant number: EP/S021892/1) and Swansea City Council.

\newpage

\bibliographystyle{ACM-Reference-Format}
\bibliography{sample-base}

\end{document}